\documentclass[aps,prl,reprint,amsmath,amssymb,longbibliography,secnumarabic]{revtex4-1}
\usepackage{graphicx}
\usepackage{bm}
\usepackage{color}
\usepackage[colorlinks=true,linkcolor=blue,citecolor=blue,urlcolor=blue]{hyperref}

\newcommand{\papertitle}{No Liouvillian Formula for the Relative Entropy of Entanglement of Two Qubits}
\newcommand{\paperauthor}{Xiao-Lan Zong and Wei Song}
\newcommand{\paperaddress}{School of Physics and Materials Engineering, Hefei Normal University, Hefei 230601, China}
\hypersetup{breaklinks=true,pdftitle={\papertitle},pdfauthor={\paperauthor}}

\newcommand{\Tr}{\operatorname{Tr}}
\newcommand{\supp}{\operatorname{supp}}
\newcommand{\rk}{\operatorname{rank}}
\newcommand{\adj}{\operatorname{adj}}
\newcommand{\diag}{\operatorname{diag}}
\newcommand{\CC}{\mathbb C}
\newcommand{\EE}{\mathcal E}
\newcommand{\ER}{E_{\mathrm R}}
\newcommand{\LL}{\mathcal L}
\newcommand{\ket}[1]{\lvert #1\rangle}
\newcommand{\bra}[1]{\langle #1\rvert}
\newcommand{\proj}[1]{\ket{#1}\bra{#1}}
\newcommand{\partitle}[1]{\emph{#1.---}\ignorespaces}
\newcommand{\dd}{\mathrm d}
\newcommand{\eps}{\varepsilon}
\newcommand{\Wr}{\operatorname{Wr}}
\newcommand{\tc}[1]{\textit{#1}\enspace}

\newcommand{\proofend}{\unskip\nobreak\hspace{0.6em}\hfill
  \mbox{\(\square\)}\par}
\begin{document}

\let\SMauthor\author
\let\SMemail\email
\let\SMaffiliation\affiliation

\makeatletter
\let\auto@bib@innerbib\@empty
\let\write@bibliographystyle\relax
\makeatother

\title{\papertitle}
\author{Xiao-Lan Zong}
\author{Wei Song}
\email[Corresponding author\enspace]{wsong1@mail.ustc.edu.cn}
\affiliation{\paperaddress}

\begin{abstract}
For almost all full-rank two-qubit entangled states, within any nonempty open interval in which the state remains entangled, the relative entropy of entanglement as a function of the white-noise fraction admits no Liouvillian expression. We rotate a Bell-diagonal state while keeping its spectrum fixed. On a fixed entangled interval, the relative entropy of entanglement is an elementary function of the white-noise fraction at zero rotation. For any sufficiently small nonzero rotation parameter, it is non-Liouvillian. Nevertheless, the Taylor series in the rotation parameter still converges, and the coefficients of all orders are elementary functions of the white-noise fraction. When two qubits share one excitation, no matter how weak the amplitude damping is, it makes the dependence of the relative entropy of entanglement on the initial population of $\ket{01}$ non-Liouvillian, whereas the entanglement of formation remains an elementary function of the initial population.
\end{abstract}
\maketitle

How much entanglement remains after adding white noise to two qubits?
For the entanglement of formation, Wootters' formula already gives the answer~\cite{Wootters}.
In 2003, Eisert asked whether, for two qubits, the relative entropy of entanglement~\cite{VP97,VP98}
also has a closed-form expression~\cite{Eisert}.

Measured in bits, the relative entropy of entanglement is defined as
\begin{equation}
 \ER(X)=\min_{S\ {\rm separable}}\Tr X(\log_2 X-\log_2 S).
 \label{ree}
\end{equation}
If $\supp X\not\subseteq\supp S$, the objective function takes the value $+\infty$.
For two qubits, $S$ is a separable state if and only if its
partial transpose $S^\Gamma$ on the second qubit is positive semidefinite~\cite{Peres,HHH}.
Given a full-rank state $S$ on the boundary of the set of separable states,
one can identify all input states for which $S$ is the optimal solution~\cite{Ishi,MI,FG,GGF}.
Conversely, to find $S$ from $X$, one needs to solve equations involving matrix logarithms~\cite{MI}.
Even if the closest separable state has no simple expression,
can the minimum itself still be expressed by a simple formula?

We prove that, for almost all full-rank entangled input states,
on any nonempty open interval along the white-noise line in which the state remains entangled,
even the minimum itself admits no Liouvillian expression.

For a Bell-diagonal state, $\ER$ can be written using only the binary entropy.
We construct a rotation that preserves the spectrum of the state at any white-noise fraction,
yet makes $\ER$ decrease at second order in the rotation parameter on a fixed entangled interval.
No matter to which order the Taylor series in the rotation parameter is truncated,
the resulting finite sum is an elementary function of the white-noise fraction,
whereas the exact curve is non-Liouvillian.

Along the Bell-diagonal line, the closest separable state has only its eigenvalues varying with the white-noise fraction.
After the rotation, its eigenbasis also varies.
For a known input line, the second, third, and fourth derivatives of $\ER$ determine the closest separable state at a generic point,
with the remaining ambiguity arising only from the multiple solutions of algebraic equations.

{\setlength{\baselineskip}{11pt}
\partitle{Class of formulas}
Starting from the field of rational functions $K=\CC(p)$, we allow finitely many extensions.
At each step one may adjoin an element algebraic over the preceding field, an antiderivative of an element of that field,
or the exponential of such an antiderivative.
The resulting class of Liouvillian functions contains all elementary functions and many non-elementary functions,
such as the error function and Fresnel integrals.
We discuss these functions only locally, and allow arbitrary complex numbers as constants,
including the matrix elements of the initial state.\par}

\partitle{Loss of a shared excitation}
Two qubits share one excitation and undergo independent amplitude damping,
with the same survival probability $b$ on each qubit.
Once the excitation is lost, the two qubits are in $\ket{00}$.
The resulting generalized Horodecki state is~\cite{MI,HBM}
\begin{align}
 X_{b,\alpha}&=(1-b)\proj{00}+b\proj{\psi_\alpha},\nonumber\\
 \ket{\psi_\alpha}&=\sqrt{\alpha}\ket{01}+\sqrt{1-\alpha}\ket{10}.
 \label{ranktwo}
\end{align}
\begingroup
\setlength{\baselineskip}{11pt}
\setlength{\abovedisplayskip}{6pt plus 1pt minus 2pt}
\setlength{\belowdisplayskip}{\abovedisplayskip}
\setlength{\abovedisplayshortskip}{\abovedisplayskip}
\setlength{\belowdisplayshortskip}{\abovedisplayskip}
Fix the probability $1-b$ of losing the excitation, and vary the initial population $\alpha$ of $\ket{01}$.
When $b=1$, both entanglement measures equal the binary entropy
$H_2(\alpha)$~\cite{Wootters,VP98}.
Under amplitude damping, the concurrence decreases to
$2b\sqrt{\alpha(1-\alpha)}$~\cite{HBM}.
Therefore, the entanglement of formation is~\cite{Wootters}
\[
 E_{\mathrm F}(X_{b,\alpha})=
 H_2\!\left(\frac{1+\sqrt{1-4b^2\alpha(1-\alpha)}}{2}\right).
\]
For any given $b$, the above expression is an elementary function of $\alpha$.

\textit{Theorem 1.} For any $0<b<1$,
the function $\alpha\mapsto\ER(X_{b,\alpha})$
is non-Liouvillian on any nonempty open subinterval of $(0,1)$.

For fixed $b$ and a given $\alpha\ne1/2$, the slope $\dd\ER/\dd\alpha$
uniquely determines the product $zv$ of two parameters of the closest separable state (Sec.~S4).
The stationarity condition gives a quadratic equation for $v$.
As a rational function of $z$, the discriminant
has a simple pole and therefore cannot be the square of a rational function.
Thus the slope determines, up to algebraic ambiguity, the ratio $G$ of the two eigenvalues
of the single-excitation block of $S$ and its logarithm $\ln G$.
Moreover, either of $G$ and $\ln G$ can be determined from the other by algebraic equations.
As $\alpha$ approaches $0$ or $1$, $G$ tends to infinity in both cases~\cite{SM}.
In proving the main result, we will use three pairs of such functions.

\partitle{White noise}
In Eq.~\eqref{ranktwo}, the spectrum is fixed as $(1-b,b,0,0)$,
and what varies with $\alpha$ is the vector $\ket{\psi_\alpha}$.
Now we fix the eigenvectors and consider the case where the eigenvalues vary.
Let $\Omega$ be the set of all full-rank two-qubit entangled states,
and take the Lebesgue measure on the affine space of trace-one Hermitian matrices.
For $\rho\in\Omega$, let
\begin{equation}
 X(p)=(1-p)I/4+p\rho,\qquad
 p_c=\frac{1}{1-4\lambda_{\min}(\rho^\Gamma)} .
 \label{noise}
\end{equation}
Here $p$ is the weight of the initial state, and $1-p$ is the white-noise fraction.
The prime denotes differentiation with respect to $p$.
In the range $0\le p\le1$, the smallest eigenvalue of $X(p)^\Gamma$
changes sign at $p_c$, so $X(p)$ is entangled if and only if $p>p_c$.

\textit{Theorem 2.} There exists an open dense subset of $\Omega$ with full Lebesgue measure
such that, for every $\rho$ in it, $\ER(X(p))$ and its second derivative
are non-Liouvillian on any nonempty open subinterval of $(p_c,1)$.

Every nonempty open region in $\Omega$ contains such an initial state $\rho$
and a short segment of the white-noise line starting from that state.
Therefore, no formula that is Liouvillian along white-noise lines
can hold on any nonempty open region of $\Omega$.
This obstruction persists even far from the separability threshold, in the region where $\ER$ is real-analytic.
Along the same white-noise lines, the concurrence is a piecewise algebraic function of $p$,
and hence on each branch the entanglement of formation is an elementary function of $p$~\cite{Wootters}.

\endgroup
\partitle{Geometry of the minimum}
Let $\EE=(\ln 2)\ER$ and $H=X'=\rho-I/4$.
For any $X\in\Omega$, its closest separable state $S$ is unique and positive definite,
and is a real-analytic function of $X$~\cite{SM}.
Since the partial transpose of $S$ has rank $3$,
$S$ lies on the smooth part of the boundary $D(S)=\det(S^\Gamma)=0$.
Let $W=(\adj S^\Gamma)^\Gamma$ and $\LL_S=\mathrm D\ln(S)$, where $\adj$ denotes the adjugate and $\LL_S$ the Fr\'echet derivative of the matrix logarithm.
From the stationarity condition one obtains~\cite{Ishi,MI,FG,GGF}
\begin{equation}
 \LL_S(X)=I-\lambda W,\qquad \lambda>0 .
 \label{stat}
\end{equation}

Fix the reference state as $S(p)$ and vary the noise strength.
Since $\Tr S'=\Tr WS'=0$,
the relative entropy of the input state with respect to this fixed reference state
has the same slope at $p$ as the minimum.
The effect of the variation of $S$ with $p$ appears only from the second-order term onward.
Let $V(p)=\Tr X(p)\ln S(p)$.
Differentiating Eq.~\eqref{stat} gives~\cite{SM}
\begin{align}
 V'&=\Tr H\ln S,\qquad V''=Q[S',S'],\nonumber\\
 \EE''&=\Tr(H^2X^{-1})-Q[S',S'] .
 \label{response}
\end{align}
Here, $Q$ is the Hessian of
$-\Tr X\ln S-\lambda D(S)$ with respect to $S$, evaluated on the common tangent space $\Tr T=\Tr WT=0$.
The term $-\lambda\,\mathrm D^2D(S)$ reflects the curvature of the boundary of the set of separable states.

Since $[X,H]=0$, the second derivative with respect to $p$ of the relative entropy in nats at fixed reference state
is exactly the classical Fisher information of the input spectrum $\{x_i(p)\}$,
$\sum_i(x_i')^2/x_i$.
The second term in Eq.~\eqref{response} characterizes how much the relative entropy can decrease at second order
when the reference state is allowed to move along the boundary.
Let $\mathcal D(X\Vert S)=\Tr X(\ln X-\ln S)$. Then
\[
 \mathcal D(X(p+h)\Vert S(p))-\EE(p+h)
 =\tfrac12 h^2 Q[S',S']+O(h^3).
\]
Since $Q$ is positive definite on the tangent space, as long as $S'\ne0$, the coefficient of the quadratic term is strictly positive.
Moreover, since the Fisher information is a rational function of $p$,
for the input states in Theorem~2, $Q[S',S']$ itself
is non-Liouvillian on any open subinterval of $(p_c,1)$.

\partitle{Three measurement probabilities}
From the derivatives of the optimal value, one can sometimes infer back the variables eliminated during minimization~\cite{WL}.
Here, with the help of these derivatives, we obtain the three eigenvalue ratios of $S$ and their logarithms.
When the eigenvalues of $S$ are all distinct, write
$S=\sum_{i=0}^3s_iP_i$, where $s_0>s_1>s_2>s_3$.
Let
\begin{equation}
 a_i=\Tr XP_i,\qquad G_j=s_0/s_j,\qquad j=1,2,3.
 \label{prob}
\end{equation}
When $X$ is measured in the eigenbasis of the optimal state $S$ as the measurement basis,
$a_i$ is the probability of obtaining outcome $i$.
To extract $a_1,a_2,a_3$ separately, for $j=1,2,3$,
replace $\ln s_j$ by $\ln s_j-\theta_j$.
Under the constraints $\Tr S=1$ and $D(S)=0$,
let $V(p,\theta)$ denote the value taken by $\Phi$ in the following expression at the stationary point near $S$:
\begin{equation}
 \Phi=\Tr X\ln S-\sum_{j>0}\theta_j a_j,\qquad
 F_j=\ln G_j+\theta_j .
 \label{shift}
\end{equation}
These offsets are introduced only to assist the computation.
The corresponding stationary-point branch is analytic near $\theta=0$,
and at $\theta=0$ gives the optimal value
$V(p,0)=V(p)$ of the original physical problem~\cite{SM}.
Since the constraints do not depend on $p,\theta$, we have
\begin{equation}
 V_{\theta_j}=-a_j,\qquad V_p=-\sum_{j>0}F_j\Tr HP_j .
 \label{env}
\end{equation}
Therefore, $\partial_{\theta_j}\partial_p^k V=-\partial_p^k a_j$.
From the variation of these measurement probabilities with $p$,
one can determine the response of the derivatives of $V$ of all orders to the offsets.

\partitle{Recovering the closest state}
Write $G=(G_1,G_2,G_3)$ and $F=(F_1,F_2,F_3)$. Assume that at $\theta=0$, $G'\ne0$, and that the following three matrices
\begin{equation}
 \partial_\theta G,\qquad \partial_\theta F,\qquad
 M=\big(a_j^{(k)}\big)_{k=2,3,4\,;\,j=1,2,3}
 \label{tests}
\end{equation}
are all nonsingular. We will prove that, under these conditions,
$\EE''$ is non-Liouvillian in a neighborhood of this point.

Choose a set of local coordinates such that the $s_i$ and the matrix elements of $P_i$
are rational functions of these coordinates~\cite{SM}.
For fixed $p,\theta$, we have
\begin{equation}
 \mathrm d\Phi=\sum_i (a_i/s_i)\,\mathrm ds_i
                     -\sum_{j>0} F_j\,\mathrm da_j .
 \label{variation}
\end{equation}
It is only at this step that we treat the three components of $F$ as independent variables.
Combining the fifteen components of $\mathrm d\Phi+\lambda\,\mathrm dD(S)=0$
with $D(S)=0$ gives sixteen rational equations $R(p,z)=0$.
The nineteen unknowns $z$ consist of the fifteen coordinates describing the quantum state, $\lambda$, and the three $F_j$.

Eliminating $F$ from $R=0$ using $F-\ln G=\theta$
recovers the original nonsingular stationary-point system~\cite{SM}.
Therefore, $R_z$ has rank sixteen.
For fixed $p$, we have $R_z z_\theta=0$ and
$(F-\ln G)_z z_\theta=I_3$,
so the columns of $z_\theta$ form a basis of $\ker R_z$.

Since $\mathrm d\ln G_j=\mathrm dG_j/G_j$,
the entries of the Jacobian of the full system are all rational functions of $p,z$.
For fixed $\theta$, implicit differentiation shows that the components of $z_p$ are also rational functions of $p,z$.
By Eq.~\eqref{env}, for every $k\ge1$,
$\partial_p^k V$ is a rational function of $p,z$.

Eliminating these three degrees of freedom requires three mutually independent conditions.
When choosing derivatives, we start from the second derivative,
because at this order the term in Eq.~\eqref{response} coming from the input state is already a rational function.
Consider the following three triples:
\begin{equation}
 G,\qquad F,\qquad (V_{pp},V_{ppp},V_{pppp}).
 \label{triples}
\end{equation}
By Eq.~\eqref{env}, the Jacobian of the last triple with respect to the offsets is $-M$.
Therefore, for any of the above triples $Y$, the conditions in Eq.~\eqref{tests} ensure that
$Y_z z_\theta$ is invertible.
This means that $Y_z$ is injective on $\ker R_z$.
After adding the three components of $Y$ as additional conditions to the original system,
the Jacobian of the resulting system is nonsingular,
and hence the components of $z$ are algebraic over $K(Y)$~\cite{SM,Sed}.

The last triple links the closest separable state to the curvature $\EE''$.
When $\theta=0$, Eq.~\eqref{response} shows that
$V''+\EE''$ is a rational function of $p$.
Therefore, $\EE'',\EE'''$, and $\EE^{(4)}$ determine this triple,
and hence determine $S$, with the remaining ambiguity coming only from the choice among finitely many local branches.
The matrix elements of $S$ and the components of $G$ and $F$
are all algebraic over $K\big(\EE'',\EE''',\EE^{(4)}\big)$.

\partitle{Why the logarithms cannot cancel}
The key obstruction comes from the first two triples in Eq.~\eqref{triples}.
At $\theta=0$, the triples $G$ and $F=\ln G$ determine each other algebraically over $K$,
so $K(G,F)$ is an algebraic extension of both $K(G)$ and $K(F)$.

By the third triple, the components of $G$ and $F$ each satisfy algebraic equations
whose coefficients lie in the differential field generated by $\EE''$ over $K$.
If $\EE''$ were a Liouvillian function, then adjoining $G,F$ to this differential field would yield a field
that embeds into a Liouvillian extension of $K$ whose constant field is $\CC$~\cite{SM}.
This embedding preserves both the original algebraic dependence relations
and the differential relations $F_j'=G_j'/G_j$.
Therefore, by Rosenlicht's proposition (see page~21 of~\cite{Rosen}),
the components of $G$ and $F$ are algebraic over $K$.
Moreover, since the original function germs satisfy $G_j=\exp F_j$,
for each $j$, $G_j$ and $F_j$ can only be constants
(see page~22 of~\cite{Rosen}).
This contradicts $G'\ne0$.

\begingroup
\setlength{\abovedisplayskip}{6pt plus 1pt minus 2pt}
\setlength{\belowdisplayskip}{\abovedisplayskip}
\setlength{\abovedisplayshortskip}{\abovedisplayskip}
\setlength{\belowdisplayshortskip}{\abovedisplayskip}
\partitle{Two noise lines with the same spectrum}
We need to find an input state such that the above conditions hold simultaneously at the same noise strength.
For a full-rank Bell-diagonal state satisfying $x_0>1/2$,
the eigenvalues of its closest separable state satisfy $s_0=1/2$,
and for $j>0$, $s_j\propto x_j$.
Therefore, $\ER=1-H_2(x_0)$~\cite{VP97,VP98}.
However, in this case $a_i=x_i$ are affine functions of $p$,
so the matrix $M$ in Eq.~\eqref{tests} is the zero matrix.

Now rotate the input state by a fixed global unitary.
Choose a magic basis~\cite{Wootters} consisting of Bell states with specified phases,
namely $(i\Phi^+,\Phi^-,\Psi^+,i\Psi^-)$, and let
\begin{align}
 x(p)&=\tfrac1{20}(5+8p,5-p,5-3p,5-4p),\nonumber\\
 X_\eps(p)&=e^{i\eps B}\diag(x(p))e^{-i\eps B}.
 \label{family}
\end{align}
The only nonzero matrix elements of $B$ are $B_{0j}=B_{j0}=1$, where $j>0$.
For each $p$, $X_0(p)$ and $X_\eps(p)$ have the same spectrum.
When $\eps$ is sufficiently small, both are full-rank entangled states
throughout the interval $3/4\le p\le7/8$. Write
\begin{align}
 t&=1-x_0,\quad r_j=x_j/(2t),\quad d_j=1/2-r_j,\nonumber\\
 D_j&=x_0-x_j,\quad L_j=\ln(t/x_j),\quad \mu=2(x_0-t).
 \label{notation}
\end{align}
When $\eps=0$, the spectrum $s^*=(1/2,r_1,r_2,r_3)$ of the optimal state
is nondegenerate throughout the interval.
At this point the eigenbases of the input state and the optimal state coincide, so $\mathrm da_i=0$ at fixed $X$.
Hence, when the offsets are sufficiently small, the original optimal solution remains a stationary point~\cite{SM}.

First take the complex conjugate in the computational basis, and then swap the two qubits;
the input state remains invariant.
When the rotation parameter $\eps$ is sufficiently small, this symmetry guarantees that the singlet remains in the kernel of $S^\Gamma$.
Since $(\proj{\Psi^-})^\Gamma=I/2-\proj{\Phi^+}$,
the Bell overlap $\langle\Phi^+|S|\Phi^+\rangle$ always equals $1/2$.

First rotate the input state by angle $\eps$ only in the plane spanned by the $0$-th and $j$-th basis vectors.
The signs of the remaining two basis vectors can each be changed independently without affecting the input state.
This symmetry forces the eigenbasis of the optimal state to rotate only within the same plane as well~\cite{SM}.
Let its rotation angle be $u$; then
\begin{align}
 s_0-\tfrac12&=(s_0-s_j)\sin^2u,\nonumber\\
 a_j-x_j&=D_j\sin^2(u-\eps).
 \label{pair}
\end{align}
Increasing $|u|$ allows $s_0$ to take a larger value.
When $u$ and $\eps$ do not coincide, part of the probability is transferred from level $0$ to level $j$.

Reversing the sign of $\eps$ also reverses the sign of $u$, so $u=b_j\eps+O(\eps^3)$.
In the generator $\eps B$, replace each pair of entries $(0,j)$ and $(j,0)$ by a common value $\eps_j$, with the three $\eps_j$ independent.
The eigenvalues $s_i$ of $S$ and the measurement probabilities $a_i$ are even functions of each $\eps_j$, so there are no mixed terms at second order~\cite{SM}.
We now set $\eps_j=\eps$ for all $j>0$.
Expanding $s_i$ as $s_i=s_i^*+\eps^2v_i+O(\eps^4)$,
Eq.~\eqref{pair} gives $v_0=\sum_{j>0}d_j b_j^2$.
Since $x_j/r_j=2t$ and $\sum_i v_i=0$,
the contribution of the eigenvalue changes to the coefficient of the $\eps^2$ term in $\Phi$ is
\[
 2x_0v_0+2t\sum_{j>0}v_j=\mu v_0 .
\]
To second order, for every unit of probability transferred from level $0$ to level $j$,
$\Phi$ decreases by $L_j+\theta_j$.
Adding these two contributions gives
\begin{equation}
 \sum_{j>0}\left[\mu d_j b_j^2-D_j(L_j+\theta_j)(b_j-1)^2\right].
 \label{gain}
\end{equation}
Since $D_j>\mu/2$ and $L_j>2d_j$,
when the offsets are sufficiently small, each quadratic term in the sum is a strictly concave function of $b_j$.
Maximizing it gives
\begin{equation}
 b_j=\frac{D_j(L_j+\theta_j)}{D_j(L_j+\theta_j)-\mu d_j}.
 \label{bj}
\end{equation}
\endgroup
When the offsets are zero, $b_j>1$.
Therefore, to first order, the eigenbasis of the optimal state
rotates farther in each $0j$ plane than the eigenbasis of the input state does.
Since the rotation does not change the entropy of the input state, Eq.~\eqref{gain} gives
\begin{equation}
 \ER(X_0(p))-\ER(X_\eps(p))
 =\frac{\eps^2}{\ln 2}\sum_{j>0}\mu d_j b_j+O(\eps^4).
 \label{gap}
\end{equation}
Thus this rotation preserves the spectrum while making $\ER$ decrease at second order in the rotation parameter.
When $\eps$ is sufficiently small,
\[
 \ER(X_\eps(p))=1-H_2(x_0)+\sum_{m\ge1}C_{2m}(p)\eps^{2m},
\]
where each $C_{2m}$ is a rational function of $p,L_1,L_2,L_3$.
When solving order by order, the coefficient matrix of the linear system to be solved is always the same,
and only the right-hand side changes with the order~\cite{SM}.
The series converges uniformly on $[3/4,7/8]$.
No matter to which order the Taylor series is truncated, the resulting finite sum is an elementary function of $p$.
Below we use the second-order term to verify that the exact curve satisfies the rank conditions in Eq.~\eqref{tests}.

\partitle{Independence of the three responses}
Let $h_i=a_i/s_i$ and $w_j=b_j^2$.
By Eq.~\eqref{bj}, $w_j$ can serve as local coordinates for the offsets.
When the rotation is performed only in the $0j$ plane, with the basis fixed,
Eq.~\eqref{pair} gives $\mathrm ds_0=-\tan^2 u\,\mathrm ds_j$.
Adjust $s_k$ ($k\ne0,j$) accordingly to keep the trace unchanged.
From the stationarity condition we obtain $h_j-h_k=(h_0-h_k)\tan^2u$.
Since $h_0-h_k=\mu$ when the eigenbases of the input state and the optimal state coincide,
adding the second-order contributions of the individual planes gives~\cite{SM}
\[
 h_j-h_k=\eps^2\mu(w_j-w_k)+O(\eps^4).
\]
Suppose a variation is made at zero offset such that the coefficients of $\eps^2$ in the three eigenvalue ratios $G_j$ remain unchanged.
By the normalization condition, $\delta v_i=0$ for all $i$,
and hence $\sum_{j>0}d_j\delta w_j=0$.
Using the relation $D_j(1-1/b_j)=\mu d_j/L_j$ in Eq.~\eqref{pair} gives
\[
 \delta h_j=\eps^2\mu\frac{d_j}{r_jL_j}\delta w_j+O(\eps^4).
\]
Therefore, $(d_j/(r_jL_j)-1)\delta w_j$ is independent of $j$.
Taking $z=1/(2r_j)$ in the inequality $\ln z<z-1$
shows that the coefficients of the $\delta w_j$ are all positive.
Thus the above weighted sum can vanish only when $\delta w=0$.
Hence the coefficient matrix of the leading term in the expansion of $\partial_\theta G$ is invertible.
Moreover, $\partial_\theta F=I_3+O(\eps^2)$.

When the offsets are zero, $a_j=x_j+\eps^2f_j+O(\eps^4)$, where
\begin{equation}
 f_j=D_j\left(\frac{\mu d_j}{D_jL_j-\mu d_j}\right)^2,\quad
 L_j=\ln\frac{15-8p}{5-c_jp},
 \label{fj}
\end{equation}
and $(c_1,c_2,c_3)=(1,3,4)$.
If there exist constants $A_j$ such that $\sum_j A_j f_j''=0$,
then $\sum_j A_j f_j$ is an affine function.
Below we analytically continue only the functions in Eq.~\eqref{fj} beyond the physical range of $p$.
As $p\uparrow5/4$, $f_3\sim1/(3L_3^2)$,
which tends to zero more slowly than $5/4-p$, while $f_1,f_2$ are both analytic at this point.
Therefore $A_3=0$.
As $p\uparrow10/7$, $f_1$ diverges while $f_2$ remains finite~\cite{SM},
so $A_1=0$.
Since $f_2$ has a double zero at $5/8$, we must have $A_2=0$.

Therefore, there exists at least one point $p_*$ in the interior of the interval
at which the Wronskian of the three functions $f_j''$ is nonzero~\cite{BD}.
By joint analyticity,
\begin{equation}
 \label{wronskian}\det M=\eps^6\Wr(f_1'',f_2'',f_3'')+O(\eps^8).
\end{equation}
Moreover, $G_j'=(t/x_j)'+O(\eps^2)\ne0$.
Therefore, for any sufficiently small nonzero $\eps$,
all the above conditions hold simultaneously at the same point $p_*$.

\partitle{From one input to almost all inputs}
Take $\rho=X_\eps(p_*)$; then the white-noise line in Eq.~\eqref{noise}
can be written as $X_\eps(p_*p)$.
After this rescaling, $G'$ is multiplied by $p_*$,
the row of $M$ corresponding to the $k$-th derivative is multiplied by $p_*^k$,
while $\partial_\theta G$ and $\partial_\theta F$ remain unchanged.
Therefore, all conditions hold at $p=1$.
In $\Omega$, the input states for which the spectrum of the optimal state is nondegenerate
form a connected open set of full measure~\cite{SM}.
On this set, multiply $\|G'\|^2$ at $p=1$
by the determinants of the three matrices in Eq.~\eqref{tests}.
The resulting function is real-analytic and is nonzero at least at one point.
Hence the measure of its zero set is zero~\cite{Mityagin}.

\partitle{Extension from one noise strength to the whole interval}
By continuity, for every input state in an open dense subset of $\Omega$ of full measure,
the above conditions hold when $p$ approaches $1$ sufficiently closely from the left.
For the white-noise lines corresponding to these input states,
as well as for the rotated lines in Eq.~\eqref{family},
$\EE''$ remains analytic on the entire interval $(p_c,1)$, even if the eigenvalues of the optimal state cross.

If $\EE''$ and its derivatives of all orders satisfy a polynomial relation with coefficients in $K$ near some point,
then this relation holds on the entire interval, because clearing denominators yields an analytic identity.
Therefore, the function germs of $\EE''$ at any two points satisfy exactly the same differential polynomial relations,
and the differential fields they generate over $K$ are mutually isomorphic.

If one of these differential fields can be differentially embedded into a Liouvillian extension of $K$ whose constant field is $\CC$,
then all the others can be as well.
However, the above criterion has already ruled out this possibility at one point.
Therefore, $\EE''$ is non-Liouvillian on any open subinterval.
Since the class of Liouvillian functions is closed under differentiation, $\EE$ also has this property.
This proves Theorem~2.\proofend

\partitle{Discussion}
Equation~\eqref{response} shows that the non-Liouvillian nature of the curvature $\EE''$ in Theorem~2
originates from the variation of the closest separable state with $p$.
The states at the same $p$ on the two lines in Eq.~\eqref{family} have the same spectrum,
so the classical Fisher information of their common spectrum is a rational function of $p$.
Along the Bell-diagonal line, only the eigenvalues of $S$ vary.
After the rotation, the eigenbasis of $S$ must also vary with $p$,
because if it remained fixed, all $a_j$ would be affine functions of $p$.

As long as the rotation parameter is sufficiently small, the two entanglement curves can be made arbitrarily close throughout the interval $[3/4,7/8]$.
Since any finite partial sum of the Taylor series is an elementary function of $p$,
for any sufficiently small nonzero rotation parameter, no matter to which order the series is truncated,
the remainder is non-Liouvillian.

Under amplitude damping, as $b\to1$,
$\ER$ tends to its pure-state value $H_2(\alpha)$.
When $0<b<1$, however, among the two entanglement measures only the entanglement of formation
remains an elementary function of $\alpha$.

These two theorems also apply to the Rains bound on distillable entanglement,
because for two qubits the Rains bound equals $\ER$~\cite{MI,GGF}.
Our results do not rule out finding an implicit solution~\cite{Park},
or expressing $\ER$ in terms of special functions outside the class of Liouvillian functions,
nor do they prevent efficient numerical computation of it~\cite{FF}.
Which white-noise lines admit a Liouvillian formula for $\ER$
remains to be further classified.


\onecolumngrid
\clearpage
\par
\setcounter{page}{1}
\setcounter{section}{0}
\setcounter{subsection}{0}
\setcounter{equation}{0}
\renewcommand{\theHequation}{SM.\arabic{equation}}

\setcounter{secnumdepth}{2}
\renewcommand{\thesection}{S\arabic{section}}
\renewcommand{\thesubsection}{\thesection.\arabic{subsection}}
\renewcommand{\theequation}{S\arabic{equation}}
\renewcommand{\thepage}{S\arabic{page}}

\makeatletter
\frontmatter@init
\let\author\SMauthor
\let\email\SMemail
\let\affiliation\SMaffiliation
\let\maketitle\frontmatter@maketitle
\def\title@column#1{\minipagefootnote@init#1\minipagefootnote@foot}
\let\close@column\newpage
\@booleanfalse\twocolumn@sw
\@booleanfalse\titlepage@sw
\makeatother
\let\OriginalLabel\label
\newcommand{\SMfrontlabel}[1]{\OriginalLabel{sm:#1}}
\let\label\SMfrontlabel
\title{Supplemental Material for\texorpdfstring{\\}{}
\papertitle}
\author{Xiao-Lan Zong}
\author{Wei Song}
\email[Corresponding author\enspace]{wsong1@mail.ustc.edu.cn}
\affiliation{\paperaddress}
\maketitle
\let\label\OriginalLabel
\newcommand{\smclaim}[1]{\par\smallskip\noindent\textbf{#1.}\enspace}

\noindent
To prove Theorem~2, we first examine in Section~S1 how the closest separable state varies with the input state. Section~S2 gives a sufficient condition for determining that a function is non-Liouvillian. Section~S3 constructs, by rotating the Bell basis, a family of states satisfying this condition. Section~S4 applies the same criterion to the amplitude-damping family of states in Theorem~1.

\section{Regularity and the set of inputs with simple optimal spectrum}
In the following, natural logarithms are used, and we write $\EE=(\ln 2)\ER$.
On the white-noise line $X(p)=I/4+pH$, where $H=\rho-I/4$, we have
\[
 \EE(p)=\Tr X(p)\ln X(p)-V(p),\qquad
 V(p)=\max_{S\ {\rm PPT}}\Tr X(p)\ln S .
\]
Here $\Gamma$ denotes partial transposition on the second qubit.
For two qubits, the positive partial transpose (PPT) condition is equivalent to separability~\cite{Peres,HHH}.
We first prove that, on the entire set $\Omega$ of full-rank entangled states,
the states attaining the maximum of the objective function vary analytically with the input state.
Only when examining the responses of the individual eigenvalues and eigenvectors separately do we need to assume that the spectrum is nondegenerate.

\smclaim{The active constraint}
For $X\in\Omega$, compactness of the feasible set and upper semicontinuity of the objective function imply that the maximum is attained.
Taking $S=I/4$ gives a finite value of the objective function, so the optimal state satisfies $S>0$.
Its partial transpose must be singular.
Otherwise, moving a small step from $S$ in the direction toward $X$ yields a state that still satisfies the constraint, and concavity implies that the objective function value increases.

The kernel of $S^\Gamma$ contains no product vector,
because for nonzero $a,b$,
\[
 \langle a,b|S^\Gamma|a,b\rangle=\langle a,\bar b|S|a,\bar b\rangle>0 .
\]
On the other hand, every two-dimensional subspace contains a product vector.
Represent two linearly independent vectors by their $2\times2$ coefficient matrices $A,B$.
The homogeneous quadratic polynomial $\det(uA+vB)$ has at least one nonzero solution
$(u,v)\ne(0,0)$ over $\CC$, even if the polynomial vanishes identically.
The corresponding matrix is nonzero and has rank one.
Therefore, $\dim\ker S^\Gamma=1$.

In a neighborhood of $S$, the remaining three eigenvalues remain positive.
In this neighborhood, the PPT constraint can be written as $D(S)=\det(S^\Gamma)\ge0$.
Since
$\left.\frac{\dd}{\dd u}D(S+uT)\right|_{u=0}=\Tr WT$,
the gradient of $D$ in the ambient space of Hermitian matrices is $W=(\adj S^\Gamma)^\Gamma$.
Moreover, $W\ne0$ and $\Tr SW=4D(S)=0$,
so $W$ is linearly independent of $I$.

\smclaim{Stationarity}
Let $R_u=(S+uI)^{-1}$.
Using the integral representation of the logarithm gives
\[
 \ln S=\int_0^\infty\big[(1+u)^{-1}I-R_u\big]\,\dd u,\qquad
 \LL_S(T)=\mathrm D\ln(S)[T]=\int_0^\infty R_u T R_u\,\dd u .
\]
The map $\LL_S$ is self-adjoint with respect to the trace inner product.
For every nonzero Hermitian matrix $T$, we have $\Tr T\LL_S(T)>0$,
so $\LL_S$ is invertible. Also, $\LL_S(S)=I$.
The corresponding multiplier equation is $\LL_S(X)+\lambda W=\nu I$, where $\lambda\ge0$.
Taking the inner product of both sides with $S$ gives $\nu=1$.
If $\lambda=0$, invertibility of $\LL_S$ gives $X=S$, which is impossible.
Therefore~\cite{Ishi,MI,FG,GGF}
\begin{equation}
 \LL_S(X)=I-\lambda W,\qquad X=S-\lambda\LL_S^{-1}(W),\qquad \lambda>0 .
 \label{opt}
\end{equation}
Conversely, for every PPT state $T$, we have
$\Tr WT=\Tr[(\adj S^\Gamma)T^\Gamma]\ge0$.
Differentiating from $S$ in the direction toward $T$,
the directional derivative of $-\Tr X\ln S$ is $\lambda\Tr WT$.
By convexity, Eq.~\eqref{opt} is also a sufficient condition for optimality.

\smclaim{Uniqueness and regularity}
Using the resolvent derivative formula $\mathrm DR_u[T]=-R_u T R_u$,
we obtain the second variation of $-\Tr X\ln S$:
\begin{equation}
 2\int_0^\infty\Tr X R_u T R_u T R_u\,\dd u
 =2\int_0^\infty\|R_u^{1/2}T R_u\sqrt X\|_2^2\,\dd u ,
 \label{hess}
\end{equation}
where $\|\cdot\|_2$ denotes the Hilbert--Schmidt norm.
When $X>0$, for every nonzero Hermitian matrix $T$,
the above second variation is strictly positive, which proves uniqueness of the optimal solution.

For any tangent vector $T$ on the boundary, we have $\Tr WT=0$.
Therefore, choosing a basis adapted to $\ker S^\Gamma$ and its orthogonal complement,
we can write $S^\Gamma$ and $T^\Gamma$ as
\[
 S^\Gamma=\begin{pmatrix}A&0\\0&0\end{pmatrix},\qquad
 T^\Gamma=\begin{pmatrix}B&h\\h^\dagger&0\end{pmatrix},\qquad A>0 .
\]
Using the Schur complement to expand the determinant gives
$D(S+uT)=-u^2\det(A+uB)h^\dagger(A+uB)^{-1}h$.
In particular,
$\mathrm D^2D(S)[T,T]=-2\det(A)h^\dagger A^{-1}h\le0$.
Therefore, the Hessian $Q$ of $-\Tr X\ln S-\lambda D(S)$
is positive definite on the common tangent space determined by $\Tr T=\Tr WT=0$.

Write $Q[T,U]=\Tr U Q^\sharp(T)$.
For fixed $X$, if $(T,\delta\lambda,\delta\nu)$
lies in the kernel of the linearized stationary-point system, then
\[
 Q^\sharp(T)-\delta\lambda\, W+\delta\nu\, I=0,\qquad \Tr T=\Tr WT=0.
\]
Taking the inner product of the first equation with $T$, the two multiplier terms cancel, and we obtain $Q[T,T]=0$.
Hence $T=0$, and linear independence of $W,I$ then gives
$\delta\lambda=\delta\nu=0$.
This proves that the Jacobian is invertible.
By the analytic implicit function theorem, a local analytic branch exists.
Along this branch, in a sufficiently small neighborhood, $S$ remains positive definite,
the three nonzero eigenvalues of $S^\Gamma$ remain positive, and $\lambda>0$.
Therefore, by Eq.~\eqref{opt}, this branch gives the unique optimal solution.
The above argument remains valid even at points where the eigenvalues of $S$ cross.
When the spectrum is nondegenerate, the spectral projectors also vary analytically with the input state;
in this case one can also introduce the offsets in Eq.~\eqref{shift} and perturb the objective function.

\smclaim{Curvature}
Along the white-noise line, we have $\Tr S'=\Tr WS'=0$.
By Eq.~\eqref{opt}, the variation of $S$ contributes zero to $V'$,
\[
 \Tr X\LL_S(S')=\Tr (I-\lambda W)S'=0.
\]
Therefore, $V'=\Tr H\ln S$.
In the above linearized system, if the input state varies at rate $H$,
the zero on the right-hand side of the first equation is correspondingly replaced by $\LL_S(H)$.
Taking the inner product of this equation with any tangent vector $T$ in the common tangent space gives
\[
 Q[S',T]=\Tr H\LL_S(T).
\]
Taking $T=S'$ and then differentiating $V'$ again.
Since $[X,H]=0$, the second derivative of $\Tr X\ln X$ is $\Tr(H^2X^{-1})$.
Thus we obtain
\begin{equation}
 V''=\Tr H\LL_S(S')=Q[S',S'],\qquad \EE''=\Tr(H^2X^{-1})-V''.
 \label{curve}
\end{equation}

\smclaim{Connectedness and measure}
In order to use only one example in the proof of Theorem~2,
we need to prove that the input states for which the spectrum of the optimal state is nondegenerate form a connected set.
First, among all positive definite states, consider the convex region determined by $\Tr XW_v<0$,
where $W_v=(\proj{v})^\Gamma$ and $v$ is an entangled unit vector.
As $v$ ranges over all entangled unit vectors, these convex regions cover $\Omega$.
All entangled unit vectors form a path-connected set.
Indeed, their coefficient matrices are all invertible.
Using the polar decomposition, the positive definite factor can be continuously deformed to $I$,
and then a continuous path can connect the two unitary factors, keeping the normalization throughout.
By the Schmidt decomposition, $W_v$ has only one negative eigenvalue $-r$,
where $0<r\le1/2$.
The corresponding projection operator $P_-$ varies continuously with $v$.
The state
\[
 X_v=(1-r)P_-+rI/4,\qquad \Tr X_v W_v=r(r-3/4)<0,
\]
belongs to the corresponding convex region.
Connecting each input state to the corresponding $X_v$ by a line segment,
and then letting $v$ vary along a continuous path, proves that $\Omega$ is path-connected.

When $S$ has degenerate eigenvalues, the orbit of largest dimension has eigenvalue multiplicities
$(2,1,1)$.
In this case the stabilizer is $U(2)\times U(1)\times U(1)$,
so the dimension of the orbit is $16-(4+1+1)=10$.
Taking the trace-one condition into account, there are at most two independent eigenvalue parameters.
When obtaining $X$ from $S$ via Eq.~\eqref{opt}, only one additional parameter $\lambda$ is needed.
Therefore, in the $15$-dimensional state space, all such exceptional input states
can be covered by countably many images of smooth maps whose domains have dimension at most $13$.
In particular, the set formed by these exceptional input states has measure zero.
By continuity of $S$, this set is relatively closed in $\Omega$.

Since the exceptional set has codimension at least two, we can modify paths appropriately so that they avoid the exceptional set.
Take any two points not in the exceptional set inside an open ball contained in $\Omega$.
From any one of these points, the rays passing through points of the exceptional set add at most one real parameter,
so the union of all these rays has dimension at most $14$.
The countably many smooth parametrizations above all have the local Lipschitz property,
so the images of these rays have $15$-dimensional measure zero.
Choose a third point in the ball that does not lie on any of these rays.
Then the two line segments connecting the first two points to the third point both avoid the exceptional set.
Cover a path in $\Omega$ by a chain of such open balls,
and in the intersection of each pair of adjacent balls choose a point outside the exceptional set.
In this way one obtains a path along which the spectrum of the optimal state is always nondegenerate.

On this connected open set, arrange the eigenvalues in decreasing order.
At $p=1$, the determinants of the three matrices in Eq.~\eqref{tests} and
$\|G'\|^2$ are real-analytic functions of the input state.
As long as their product is nonzero at some input state,
the measure of its zero set is zero~\cite{Mityagin}.
Therefore, the input states for which this product is nonzero form
an open dense subset of $\Omega$ with full measure.

\section{Algebraic recovery from the derivatives of the minimum}
After treating the three logarithms of the eigenvalue ratios in the stationary-point equations as independent unknowns, the system still has three degrees of freedom.
Under the rank conditions in the main text, the second through fourth derivatives of the minimum supply exactly the information needed to determine these three degrees of freedom.
The same argument also shows that the eigenvalue ratios and their logarithms can be determined from each other by algebraic equations.

\begin{samepage}
\smclaim{Rational coordinates}
Choose an input state whose closest separable state
$S=\sum_{i=0}^3s_iP_i$ has eigenvalues satisfying $s_0>s_1>s_2>s_3$.
We work in a neighborhood of this input state.
Let $U_*$ be the eigenbasis at the center point.
Using the Cayley parametrization, the matrix elements of the unitary matrix
can all be written as rational functions of local coordinates,
\begin{equation}
 U=U_*(I+iC)(I-iC)^{-1},\qquad P_i=U\proj{i}U^\dagger,\qquad s_0=1-\sum_{j>0}s_j .
 \label{cayley}
\end{equation}
Here $C$ is a Hermitian matrix with all diagonal entries equal to zero.
The fifteen coordinates $q$ consist of the three smaller eigenvalues
and the real and imaginary parts of the six matrix elements above the main diagonal of $C$.
At $C=0$, expressing the differential of $S$ in the eigenbasis at the center point gives
diagonal entries $\mathrm ds$ and off-diagonal entries $2i(s_j-s_i)\,\mathrm dC_{ij}$.
Since no difference between any two eigenvalues is zero, these fifteen quantities indeed serve as local coordinates.
When extending the above rational expressions to complex coordinates, replace $U^\dagger$ by $U^{-1}$.\par
\end{samepage}

\smclaim{Where the logarithms enter}
Let $a_i=\Tr XP_i$, and for $j>0$ write
$G_j=s_0/s_j$, $F_j=\ln G_j+\theta_j$.
For fixed $p,\theta$, the objective function in Eq.~\eqref{shift} can be written as
$\Phi=\ln s_0-\sum_{j>0}a_j F_j$.
Varying it gives
\[
 \mathrm d\Phi=\frac{\mathrm ds_0}{s_0}
  -\sum_{j>0}F_j\,\mathrm da_j-\sum_{j>0}a_j\,\mathrm dF_j,
 \qquad \mathrm dF_j=\frac{\mathrm ds_0}{s_0}-\frac{\mathrm ds_j}{s_j}.
\]
The variations of the three smaller eigenvalues are all contained in the last sum.
Using $\sum_i a_i=1$, we obtain
$\mathrm d\Phi=\sum_i(a_i/s_i)\,\mathrm ds_i-\sum_{j>0}F_j\,\mathrm da_j$.
It is only at this step that we treat the components of $F$ as independent variables.
Let $z=(q,\lambda,F)$; then the sixteen rational equations $R(p,z)=0$ are
\begin{equation}
 D(S)=0,\qquad \sum_i(a_i/s_i)\partial_qs_i-\sum_{j>0}F_j\partial_q a_j+\lambda\partial_qD(S)=0 .
 \label{rat}
\end{equation}

Write $\Lambda(z)=F-\ln G$, where the logarithm is taken componentwise.
Adding the condition $\Lambda=\theta$ yields the stationary-point system for the given offsets.
In particular, when $\theta=0$, its solution is the optimal solution of the original physical problem.
Since $\partial_F\Lambda=I_3$,
eliminating the variations of the three $F_j$ from the linearized system
gives exactly the nonsingular system in trace-one coordinates from Section~S1.
Therefore, $J=\partial_z(R,\Lambda)$ is invertible at zero offset,
and remains invertible in a neighborhood thereof.

Although $\Lambda$ contains logarithms, after differentiation the logarithmic terms appear only in the form
$\mathrm dG_j/G_j$.
Therefore, every entry of $J$ is a rational function of $p,z$.
Differentiating under the conditions of fixed $\theta$ and fixed $p$, respectively, gives
\begin{equation}
 z_p=-J^{-1}\begin{pmatrix}R_p\\0\end{pmatrix},\qquad z_\theta=J^{-1}\begin{pmatrix}0\\I_3\end{pmatrix}.
 \label{implicit}
\end{equation}
In particular, after fixing $p$, the three offsets can serve as local coordinates on the three-dimensional solution set of the system $R=0$.

\smclaim{Derivatives of the stationary value}
Since the variation of $S$ lies in the common tangent space of the two constraints,
it makes no contribution to the first derivative of $V(p,\theta)$.
Using $\Tr H=0$, we obtain
\begin{equation}
 V_{\theta_j}=-a_j,\qquad V_p=-\sum_{j>0}F_j\Tr HP_j=:\mathcal V_1,\qquad
 \mathcal V_{k+1}=\partial_p\mathcal V_k+(\partial_z\mathcal V_k)z_p.
 \label{recursion}
\end{equation}
The last equality is the chain rule at fixed offsets.
By Eq.~\eqref{implicit}, $z_p$ is a rational function of $p,z$.
Thus, by induction, along this solution branch,
each derivative $\partial_p^k V$ can be written as a rational expression
$\mathcal V_k(p,z)$.

\smclaim{Three ways to complete the equations}
Suppose the values of a triple of rational functions $Y(p,z)$ are known.
Adding these three conditions to Eq.~\eqref{rat}
gives nineteen equations in nineteen unknowns.
Multiplying the Jacobian of the resulting system on the right by $J^{-1}$,
it suffices to check whether a $3\times3$ matrix block is invertible,
\begin{equation}
 \begin{pmatrix}R_z\\Y_z\end{pmatrix}J^{-1}=
 \begin{pmatrix} I_{16}&0\\ *&\partial_\theta Y \end{pmatrix}.
 \label{completion}
\end{equation}
Here, $\partial_\theta Y=Y_z z_\theta$
denotes the total response of $Y$ when the offsets are varied along the solution branch.
For the three derivatives of the stationary value, Eq.~\eqref{recursion} gives
$\partial_{\theta_j}\partial_p^k V=-\partial_p^k a_j$.
Therefore
\[
 \partial_\theta
 \begin{pmatrix}\mathcal V_2\\ \mathcal V_3\\ \mathcal V_4\end{pmatrix}
 =-M,\qquad
 M=\bigl(\partial_p^k a_j\bigr)_{\substack{k=2,3,4\\ j=1,2,3}} .
\]
Taking $Y=G$ and $Y=F$, respectively, gives the other two matrices in Eq.~\eqref{tests}.

\smclaim{Why the recovery is algebraic}
Below we consider only the case of zero offset, and we work in the sense of function germs,
that is, functions that coincide in some neighborhood of the point under consideration are regarded as the same function.
Real-analytic solutions can be locally continued to complex variables.
We work in the field of meromorphic germs obtained by taking quotients of analytic germs, and write $K=\CC(p)$.
The field $K(Y)$ consists of rational expressions in the components of $Y$, with coefficients from $K$.

Invertibility of the Jacobian guarantees local uniqueness of the solution.
To explain why the solution is algebraic, suppose that some coordinate $z_i$ is transcendental over $K(Y)$.
Then one can keep $p$ and $Y$ fixed and formally differentiate the rational equations with respect to $z_i$.
The resulting nonzero vector would lie in the kernel of the Jacobian of the completed system in Eq.~\eqref{completion}.

To construct this derivation, extend $z_i$ to a maximal algebraically independent set over $K(Y)$ in $K(z)$, namely a transcendence basis.
For rational functions of this basis, let $\delta$ denote differentiation with respect to $z_i$,
while keeping the other basis elements and the elements of $K(Y)$ fixed.
In particular,
\[
 \delta z_i=1,\qquad \delta p=0,\qquad \delta Y=0 .
\]
We apply $\delta$ only to the above rational equations;
we do not apply this derivation to the identity $F=\ln G$,
nor do we require $\delta$ to commute with $\dd/\dd p$.

The remaining coordinates are algebraic over the field just constructed.
Since the field has characteristic zero, this derivation extends uniquely to the remaining coordinates.
Indeed, if $P$ is the minimal polynomial of some coordinate $u$,
then differentiating $P(u)=0$ gives
$\delta u=-(\delta P)(u)/P'(u)$,
where $\delta P$ denotes applying $\delta$ to the coefficients of $P$,
and $P'(u)\ne0$.
Applying $\delta$ to $R=0$ and to the conditions specifying the values of $Y$ gives
\[
 \delta z\ne0,\qquad R_z\delta z=0,\qquad Y_z\delta z=0.
\]
As long as $\partial_\theta Y$ is invertible, this contradicts Eq.~\eqref{completion}.
Therefore, the components of $z$ are algebraic over $K(Y)$.

At a point satisfying all the conditions in Eq.~\eqref{tests},
the three choices of $Y$ above yield the following conclusions, respectively.
\begingroup
\renewcommand{\arraystretch}{1.3}
\[
 \begin{array}{c@{\qquad}c@{\qquad}l}
 Y & \partial_\theta Y & \text{Conclusion at zero offset}\\[4pt]
 G & \partial_\theta G & F\text{ is algebraic over }K(G),\\
 F & \partial_\theta F & G\text{ is algebraic over }K(F),\\
 (\mathcal V_2,\mathcal V_3,\mathcal V_4) & -M &
 S,G,F\text{ are algebraic over } K(\EE'',\EE''',\EE^{(4)}).
 \end{array}
\]
\endgroup
For the last row, Eq.~\eqref{curve} shows that
$V''+\EE''=\Tr(H^2X^{-1})$ is a rational function of $p$.
Differentiating it once and twice more still gives rational functions.
For this reason, we can start from the curvature and use only the second, third, and fourth derivatives of the minimum.

\smclaim{A local criterion for both theorems}
Let $K\langle f\rangle=K(f,f',f'',\ldots)$ denote the differential field generated by $f$ over $K$.
A function $f$ is called Liouvillian if there is a map preserving every element of $K$ and commuting with differentiation
that embeds this differential field into a finite Liouvillian tower with constant field $\CC$.
At each step of this tower one may adjoin an algebraic element,
an element whose derivative belongs to the field obtained at the previous step,
or a nonzero element whose logarithmic derivative belongs to that field.

\textit{Lemma.} Let $K=\CC(p)$,
and let $f,G_j,F_j$ be analytic function germs with $G_j=\exp F_j$ for $j=1,\ldots,m$.
Assume that
\begin{enumerate}
\item $G,F$ are algebraic over $K\langle f\rangle$,
\item $K(G,F)$ is an algebraic extension of both $K(G)$ and $K(F)$,
\item at least one $G_j$ is not constant.
\end{enumerate}
Then $f$ is non-Liouvillian over $K$.

\tc{Proof.}
Assume that $f$ is Liouvillian.
Embed $\mathcal B=K\langle f\rangle$ into the top field of a Liouvillian tower with constant field $\CC$.
By the first assumption, after a finite algebraic extension of the top field,
the original embedding extends to $\mathcal B(G,F)$.
Since the extension of a derivation to an algebraic extension is unique,
the resulting embedding is still a differential embedding.
The constant field is also still $\CC$.
Indeed, if a new constant appeared after the extension,
then differentiating the coefficients of its monic minimal polynomial would give
a lower-degree polynomial having that constant as a root.
All coefficients of this polynomial must vanish,
so the coefficients of the original polynomial are constants and it splits completely over $\CC$.

This embedding preserves the two algebraic dependence relations in the second assumption,
as well as the identities $F_j'=G_j'/G_j$.
Thus, by Rosenlicht's proposition (see page~21 of~\cite{Rosen}),
the images of $G,F$ under this embedding are algebraic over $K$.
The original function germs naturally have the same property.
We use the exponential identities only for these original functions.
If two functions algebraic over $\CC(p)$ satisfy $G_j=\exp F_j$,
then both can only be constants (see page~22 of~\cite{Rosen}).
This contradicts the third assumption.\proofend

The second assumption concerns the relation between the two groups of functions $G$ and $F$ as a whole.
The relation $G=\exp F$ alone cannot exclude the case
$G=1+p$, $F=\ln(1+p)$, where both are elementary functions.
In this example, $K(G)=K$, while $F$ is transcendental over $K(G)$.

For Theorem~2, take $m=3$ and $f=\EE''$.
The three rows in the table above give the first two assumptions, while $G'\ne0$ guarantees the third assumption.
Section~S3 constructs an input state satisfying all these conditions.
For Theorem~1, Section~S4 needs only one pair of functions;
take $f=\EE$ and replace $p$ by $\beta$.
\section{A rotation of the Bell basis}
\newcommand{\sw}{\mathsf{Swap}}
\newcommand{\anti}{\mathcal T}
We will prove that, for the family of states in Eq.~\eqref{family}, every coefficient in the expansion of $\ER$ in powers of $\eps$ is an elementary function of $p$. To test the exact curve, we use a property of the closest separable state: its largest eigenvalue can increase while its overlap with a fixed Bell state remains exactly $1/2$.

\smclaim{The unrotated state}
Take a magic basis~\cite{Wootters} $(i\Phi^+,\Phi^-,\Psi^+,i\Psi^-)$, where $\Phi^\pm=(\ket{00}\pm\ket{11})/\sqrt2$ and $\Psi^\pm=(\ket{01}\pm\ket{10})/\sqrt2$. We use three independent real parameters $\eps_j$ in the generator $A$. For $3/4\le p\le7/8$, let
\[
 x=\tfrac1{20}(5+8p,5-p,5-3p,5-4p),\qquad
 X=e^{iA}\diag(x)e^{-iA},\qquad A_{0j}=A_{j0}=\eps_j\quad(j>0),
\]
with all other matrix entries of $A$ equal to zero. Setting $\eps_j=\eps$ gives $X_\eps(p)$ in the main text. Using the notation in Eq.~\eqref{notation}, we have
\[
 \begin{aligned}
 t&=1-x_0,   & r_j&=\frac{x_j}{2t}, & d_j&=\tfrac12-r_j,\\
 D_j&=x_0-x_j, & L_j&=\ln\frac{t}{x_j}, & \mu&=2(x_0-t).
 \end{aligned}
\]

When all three rotation parameters are zero, averaging uniformly over the bilateral Pauli operations $\sigma_\mu\otimes\sigma_\mu$, $\sigma_\mu\in\{I,\sigma_x,\sigma_y,\sigma_z\}$, is equivalent to dephasing $S$ in the Bell basis. This operation leaves $X$ invariant and preserves separability. By concavity of the objective function, it suffices to optimize over Bell-diagonal states. For such a state, the eigenvalues of the partial transpose are $1/2-s_i$, possibly in a different order. Since $x_0>1/2$, at the optimum the constraint $s_0\le1/2$ is saturated, and the remaining probabilities are proportional to the corresponding $x_j$. Therefore
\[
 s^*=(1/2,r_1,r_2,r_3),\qquad \ER(X_0)=1-H_2(x_0).
\]
Throughout the interval, no difference between any two eigenvalues vanishes. When the eigenbases of the input state and the optimal state coincide, the first variation of $P_i$ in this basis can have only off-diagonal entries, and hence $\mathrm da_i=0$ at fixed $X$. Therefore, after adding sufficiently small offsets, the original optimal state remains a stationary point. Below we take the locally unique analytic branch given in Sections~S1 and~S2. At zero offset, this branch gives exactly the closest separable state.

\smclaim{Expansion to all orders}
Let $\theta=0$ and $\eps_j=\eps$, and take the magic basis as $U_*$ in Eq.~\eqref{cayley}. When $\eps=0$, the coordinates $q_*$ are rational functions of $p$, and $F_j=L_j$. If the variation always keeps $S$ diagonal in the Bell basis, then $D(S)=\prod_i(1/2-s_i)$. From $s_0=1-\sum_{j>0}s_j$, at the optimum we have
\[
 \partial_{s_j}D=d_1d_2d_3,\qquad
 \partial_{s_j}\Phi=x_j/r_j-2x_0=-\mu,\qquad
 \lambda_*=\frac{\mu}{d_1d_2d_3}.
\]
Let $\mathcal K=\mathbb R(p,L_1,L_2,L_3)$; then $z_*\in\mathcal K^{19}$. Substituting $X_\eps(p)$ into Eq.~\eqref{rat}, denote the left-hand side of the system by $R_\eps$. For fixed $p$, all Taylor coefficients of $\mathcal A(\eps,z)=(R_\eps(p,z),\Lambda(z))$ at $(0,z_*)$ belong to $\mathcal K$. This is because every coefficient of $X_\eps$ is an affine function of $p$, $R$ is rational in $z$ and affine in $X$, and the first and all higher derivatives of $\ln G_j$ are rational functions of $z$.

Write $z=z_*+\sum_{n\ge1}z_n\eps^n$ and $J_*=\mathcal A_z(0,z_*)$. Substituting the expansion into $\mathcal A=0$ and comparing the first- and second-order terms gives
\[
 \begin{aligned}
 J_*z_1&=-\mathcal A_\eps,\\
 J_*z_2&=-\tfrac12\mathcal A_{\eps\eps}-\mathcal A_{\eps z}z_1
                 -\tfrac12\mathcal A_{zz}[z_1,z_1],
 \end{aligned}
\]
where all derivatives are evaluated at $(0,z_*)$. At order $n$, only $J_*z_n$ contains $z_n$, because multiplying by one more $\eps$ or $z-z_*$ raises the order above $n$. Hence
\begin{equation}
 J_*z_n=-[\eps^n]\mathcal A\bigl(\eps,z_*+\textstyle\sum_{k=1}^{n-1}z_k\eps^k\bigr),
 \label{order}
\end{equation}
where $[\eps^n]$ denotes extracting the coefficient of $\eps^n$. The coefficient matrix is the same at every order. Section~S2 proved that this matrix is invertible, and since all its entries belong to $\mathcal K$, induction gives $z_n\in\mathcal K^{19}$.

Since $s_0^*=1/2$, expanding $\ln s_0$ produces only the constant term $-\ln 2$ and powers of $s_0-1/2$. Therefore, every coefficient in the expansion of $V=\ln s_0-\sum_{j>0}a_jF_j$ belongs to $\mathcal K$. The entropy of the input state is independent of $\eps$, so the first and all higher coefficients of $\ER$ also belong to $\mathcal K$. By joint analyticity, every $(p,0)$ has a complex neighborhood in which the expansion converges. Taking a finite cover of $[3/4,7/8]$ gives a positive lower bound on the convergence radius in $\eps$ that is uniform over the whole interval. By Cauchy's estimates, the series converges uniformly on disks of smaller radius.

\begin{samepage}
\smclaim{A fixed Bell overlap}
Now let the three rotation parameters vary independently, and allow the offsets to take real values of sufficiently small absolute value. Let $P_\Phi=\proj{\Phi^+}$ and $\Pi_-=\proj{\Psi^-}=(I-\sw)/2$, where $\sw$ swaps the two qubits. Partial transposition gives $\Pi_-^\Gamma=I/2-P_\Phi$. Therefore, every separable state satisfies
\[
 0\le\Tr\Pi_- S^\Gamma=\tfrac12-\Tr P_\Phi S .
\]
On the branch we consider, this inequality remains an equality even when all three rotation parameters are nonzero.\par
\end{samepage}

To prove this, let $\anti$ denote the antiunitary obtained by first taking the complex conjugate in the computational basis and then swapping the two qubits. In the magic basis, $\anti$ takes the complex conjugate of each coefficient and then changes the sign of the first coefficient. Thus $\anti A\anti^{-1}=-A$ and $\anti i\anti^{-1}=-i$, so $X$ is invariant under this transformation. For any Hermitian matrix $S$,
\[
 (\anti S\anti^{-1})^{\Gamma_B}
 =\sw\,(\overline S)^{\Gamma_A}\,\sw
 =\sw\,S^{\Gamma_B}\,\sw ,
\]
where the overline denotes complex conjugation in the computational basis. This transformation preserves the constraints. Since $X$ is invariant and all probabilities $a_i$ are real, the objective function with offsets is also invariant. The transformed stationary point remains near the same unrotated state. By local uniqueness, $\anti S\anti^{-1}=S$, and hence $S^\Gamma$ commutes with $\sw$.

The singlet $\ket{\Psi^-}$ spans the entire antisymmetric subspace. Let $B_+$ be the restriction of $S^\Gamma$ to the symmetric subspace. For any state with this symmetry and unit trace,
\[
 \det S^\Gamma=\det(B_+)\langle\Psi^-|S^\Gamma|\Psi^-\rangle
 =\det(B_+)\bigl(\tfrac12-\Tr P_\Phi S\bigr).
\]
When the two eigenbases coincide, the eigenvalues of $B_+$ are $1/2-r_j>0$. As long as the rotation parameters and offsets are sufficiently small, these eigenvalues remain positive. Therefore, for states with this symmetry, the boundary condition is locally equivalent to $\Tr P_\Phi S=1/2$.

\smclaim{Two measurements in the same basis}
Let $\eta_i=\Tr P_\Phi P_i$. Measuring $X$ and the given Bell state in the eigenbasis of $S$ gives outcome $i$ with probabilities $a_i$ and $\eta_i$, respectively. Since the eigenvalues of $S$ are pairwise distinct, each $P_i$ is invariant under $\anti$. Fixing this basis and varying only the eigenvalues preserves this symmetry. The two constraints can then be written as
\[
 \sum_i s_i=1,\qquad \sum_i s_i\eta_i=\tfrac12 .
\]
Near $\eta=(1,0,0,0)$, the normal vectors of the two constraints are linearly independent. From the second constraint and $\sum_i\eta_i=1$, we obtain
\[
 s_0-\tfrac12=\sum_{j>0}(s_0-s_j)\eta_j .
\]
With this basis fixed, all $a_i$ are also fixed. The stationarity condition requires that whenever $\sum_i\mathrm ds_i=\sum_i\eta_i\,\mathrm ds_i=0$, we have $\mathrm d\Phi=\sum_i(a_i/s_i)\,\mathrm ds_i=0$. Hence the gradient vector with components $h_i=a_i/s_i$ lies in the span of the two normal vectors. When the two eigenbases coincide, $h_0=2x_0$ and $h_j=2t$ for $j>0$. Therefore
\[
 h_i=\xi+\kappa\eta_i,\qquad \kappa\big|_{A=0}=2(x_0-t)=\mu.
\]

\smclaim{One angle at a time}
In the magic basis, $\sw$ changes the sign of the basis vector numbered~3, $\sigma_x\otimes\sigma_x$ changes the signs of the basis vectors numbered~1 and~3, and $\sigma_z\otimes\sigma_z$ changes the signs of the basis vectors numbered~2 and~3. Combining these operations appropriately allows one to change the sign of any single rotation parameter. Applying the same operation to both states preserves separability, the objective function with offsets, and $P_\Phi$. By uniqueness, $s_i,a_i,\eta_i,V$ are even functions of each rotation parameter, so the second-order term contains no mixed terms $\eps_j\eps_k$ with $j\ne k$.

Let only $\eps_j$ be nonzero. Since the basis vectors not involved in the rotation can be independently sign-flipped, the matrix elements between the $0j$ block of $S$ and the rest vanish. Since $S$ is invariant under $\anti$, the off-diagonal entry in this block is purely imaginary. Therefore the eigenbasis within the block is obtained by a rotation $e^{iu\sigma_x}$. The weight of the Bell state on level $j$ is $\eta_j=\sin^2u$, while the rotation angle between the eigenbases of the optimal state and the input state is $u-\eps_j$. Hence
\begin{equation}
 s_0-\tfrac12=(s_0-s_j)\sin^2u,\qquad a_j=x_j+D_j\sin^2(u-\eps_j).
 \label{exact}
\end{equation}

\smclaim{The optimal angle}
Changing the sign of $\eps_j$ also changes the sign of $u$, so we can write $u=b_j\eps_j+O(\eps_j^3)$. To second order, the increase in $s_0$ is $d_jb_j^2\eps_j^2$. When the two eigenbases coincide, the other three levels all have $h_i=2t$, and since the trace is preserved, the contribution of the eigenvalue changes to $\Phi$ is $\mu$ times this increase. At this order, for every unit of probability transferred from level~0 to level $j$, $\Phi$ decreases by $\ln(s_0^*/r_j)+\theta_j=L_j+\theta_j$.

To test the stationarity condition directly, fix $s_j$, vary $u$, and simultaneously adjust an eigenvalue on a level $k$ not involved in the rotation so as to cancel the change in $s_0$. This preserves the symmetry and satisfies both constraints. From Eq.~\eqref{exact}, $\dd s_0/\dd u=2(s_0-s_j)\tan u$. Since $\dd a_0=-\dd a_j$, we have
\[
 0=\frac{\dd\Phi}{\dd u}=2(h_0-h_k)(s_0-s_j)\tan u
 -D_j\big[\ln(s_0/s_j)+\theta_j\big]\sin\big(2(u-\eps_j)\big).
\]
Comparing first-order terms gives $\mu d_j b_j=D_j(L_j+\theta_j)(b_j-1)$. Therefore, the coefficient of $\eps_j^2$ in $\Phi$ and the value of $b_j$ that maximizes this coefficient are, respectively,
\begin{equation}
 \mu d_jb_j^2-D_j(L_j+\theta_j)(b_j-1)^2,\qquad
 b_j=\frac{D_j(L_j+\theta_j)}{D_j(L_j+\theta_j)-\mu d_j}.
 \label{rot}
\end{equation}
Indeed, $D_j-\mu/2=t-x_j>0$, and $L_j=-\ln(2r_j)>1-2r_j=2d_j$, so as long as the offsets are sufficiently small, this quadratic function is strictly concave. At zero offset, $b_j>1$, and the coefficient of the second-order increase in $\Phi$ is $\mu d_jb_j$. Summing over $j$ and dividing by $\ln2$ gives Eq.~\eqref{gap}.

\smclaim{All three parameters}
Let $\eps_j=\eps$ and $w_j=b_j^2$. Since $s_i,a_i,\eta_i$ and $V$ are even in each $\eps_j$, the second-order contributions of the three parameters can be added directly. For $j>0$,
\[
 \eta_j=\eps^2 w_j+O(\eps^4),\qquad
 a_j=x_j+\eps^2D_j(b_j-1)^2+O(\eps^4).
\]
Substituting $s_i=s_i^*+\eps^2v_i+O(\eps^4)$ into the condition that the Bell overlap remains fixed gives $v_0=\sum_{j>0}d_j w_j$. Also $\kappa=(h_0-h_j)/(\eta_0-\eta_j)=\mu+O(\eps^2)$, and hence
\begin{equation}
 h_j-h_k=\kappa(\eta_j-\eta_k)=\eps^2\mu(w_j-w_k)+O(\eps^4),\qquad j,k>0.
 \label{v}
\end{equation}

\smclaim{Independence of the three responses}
Does there exist a nonzero infinitesimal offset that keeps all three ratios $G_j=s_0/s_j$ unchanged in their second-order expansion in $\eps$? By Eq.~\eqref{rot}, each $b_j$ depends only on the corresponding $\theta_j$, and at zero offset
\[
 \partial_{\theta_j}w_j=-\frac{2b_jD_j\mu d_j}{(D_jL_j-\mu d_j)^2}\ne0.
\]
Hence the $w_j$ can be used as local coordinates for the offsets. For fixed $p$, consider a real variation $\delta\theta$ at $\theta=0$, and assume that the first-order variations of the coefficients of the three $\eps^2$ terms in $G$ all vanish. Since
\[
 s_0=\left(1+\sum_{j>0}G_j^{-1}\right)^{-1},\qquad s_j=s_0/G_j,
\]
all $\delta v_i$ vanish. In particular, $\delta v_0=\sum_{j>0}d_j\delta w_j=0$.

Therefore, in the variation of $h_j=a_j/s_j$, the second-order term comes only from the change in the numerator. Using $\delta[(b_j-1)^2]=(1-1/b_j)\delta w_j$ and Eq.~\eqref{rot}, we obtain
\begin{equation}
 \delta h_j=\frac{\eps^2D_j}{r_j}(1-1/b_j)\delta w_j+O(\eps^4)
 =\eps^2\mu\frac{d_j}{r_jL_j}\delta w_j+O(\eps^4).
 \label{dh}
\end{equation}
Taking the variation of Eq.~\eqref{v} and comparing with the above gives
\[
 \left(\frac{d_j}{r_jL_j}-1\right)\delta w_j
 =\left(\frac{d_k}{r_kL_k}-1\right)\delta w_k,\qquad j,k>0 .
\]
At $z=1/(2r_j)$ we have $\ln z<z-1$, so the coefficients in front of the respective $\delta w_j$ are all positive. If the common value of the two sides above were nonzero, all $\delta w_j$ would have the same sign, contradicting the fact that their weighted sum is zero. Therefore $\delta w=0$, and the corresponding offset variation also vanishes. This proves that the second-order coefficient matrix of $\partial_\theta G$ is invertible. From $F=\ln G+\theta$ we also obtain $\partial_\theta F=I_3+O(\eps^2)$. Moreover, from $G_j=t/x_j+O(\eps^2)$ we obtain $G_j'=(15c_j-40)/(5-c_jp)^2+O(\eps^2)\ne0$, where $(c_1,c_2,c_3)=(1,3,4)$.

\smclaim{The final rank test}
At zero offset, Eq.~\eqref{rot} gives
\[
 a_j=x_j+\eps^2 f_j+O(\eps^4),\qquad
 f_j=D_j(b_j-1)^2=D_j\left(\frac{\mu d_j}{D_j L_j-\mu d_j}\right)^2 .
\]
Since $x_j$ is an affine function of $p$, the leading term of the $j$-th column of $M$ is $\eps^2(f_j'',f_j''',f_j^{(4)})^t$. To prove that the three functions $f_j''$ are linearly independent, suppose there exist constants $A_j$ such that $\sum_j A_j f_j''=0$ identically on $(3/4,7/8)$. Then $\sum_j A_j f_j$ is an affine function. Below we analytically continue only the functions in Eq.~\eqref{fj} beyond the physical range of $p$. For $p>0$ with $0<x_j<t$, none of the denominators of these functions vanishes, because
\[
 D_jL_j-\mu d_j=D_j(L_j-2d_j)+4td_j^2>0 .
\]
For $p>0$, the above conditions are equivalent to $5-c_jp>0$ and $10-(8-c_j)p>0$. Therefore, $f_1,f_2,f_3$ are real-analytic on $(0,10/7)$, $(0,5/3)$, and $(0,5/4)$, respectively.

At $p=5/4$, $x_3=0$. As $p\uparrow5/4$, $D_3\to3/4$, $\mu d_3\to1/2$, and $L_3\to\infty$, so $f_3\sim1/(3L_3^2)$. It tends to zero more slowly than $5/4-p$. If $A_3\ne0$, solving the affine identity above for $f_3$ would yield a function analytic at $5/4$ and vanishing there, so it would have to be $O(5/4-p)$. This contradicts the above asymptotic behavior, so $A_3=0$.

We can now continue the remaining identity further to the right, letting $p$ approach $10/7$ from the left. At this point $x_1\to t$, hence $d_1\to0$, $L_1/d_1\to2$, and $D_1-\mu/2=t-x_1\to0$. Therefore
\[
 f_1=\frac{D_1\mu^2}{(D_1 L_1/d_1-\mu)^2}\longrightarrow\infty,
\]
while $f_2$ remains finite, so $A_1=0$. Finally, $\mu$ has a simple zero at $5/8$, while $D_2,d_2,L_2$ are all positive there. Therefore, $f_2$ has a double zero there and is positive sufficiently close to the right of that point. Such a function cannot be affine, so $A_2=0$.

Hence there exists a fixed $p_*\in(3/4,7/8)$ at which the Wronskian of the three analytic functions $f_j''$ is nonzero~\cite{BD}. By joint analyticity, the expansion of $a_j$ can be differentiated term by term in $p$. Factoring out $\eps^2$ from each row gives
\[
 \det M(p_*,\eps)=\eps^6\Wr(f_1'',f_2'',f_3'')(p_*)+O(\eps^8).
\]
For all sufficiently small nonzero $\eps$, all the tests hold at the same point $p_*$, so the lemma of Section~S2 applies.

\smclaim{From one point to the entangled interval}
Take $\rho=X_\eps(p_*)$; the corresponding white-noise line is $X_\eps(p_*p)$. After rescaling, $G'$ acquires an extra factor $p_*$, the three rows of $M$ acquire extra factors $p_*^2,p_*^3,p_*^4$, respectively, while the two matrices of derivatives with respect to the offsets remain unchanged. This gives the example required in Section~S1, with all criteria holding simultaneously at $p=1$.

By Section~S1, $\EE''$ remains analytic even if the eigenvalues of the closest separable state cross. Suppose $\EE''$ satisfies a differential polynomial identity over $K$ in a neighborhood of some point. After clearing denominators, analyticity implies that this identity holds on the entire entangled interval. Therefore, the differential fields generated over $K$ by the germs of $\EE''$ at different points are mutually isomorphic. A differential embedding of any such field into a Liouvillian extension as in Section~S2 would give one at the test point.

\section{Proof of Theorem 1}
For $0<b<1$, $0<\alpha<1$ and $\alpha\ne1/2$, the input state has rank only two, yet its closest separable state is positive definite. We first prove this, and then determine an eigenvalue ratio and its logarithm from the slope of the entanglement curve.

\smclaim{Reduction to a real block}
In Eq.~\eqref{ranktwo}~\cite{MI}, fix $0<b<1$, and let $a=1-b$, $\beta=b(2\alpha-1)$, and $x=\tfrac12\sqrt{b^2-\beta^2}$. Below, primes denote differentiation with respect to $\beta$ on the two intervals $(-b,0)$ and $(0,b)$ separately. Conjugating by $\diag(1,e^{i\varphi})^{\otimes2}$ and then averaging over the phase eliminates coherence between different excitation sectors. Averaging the resulting matrix with its complex conjugate then makes the middle block real. Both steps leave $X$ invariant and preserve separability. By concavity of $\Tr X\ln S$, one can choose an optimal state $S$ such that $X$ and $S$ are written in the computational basis as, respectively,
\begin{equation}
 X=a\oplus\tfrac12(bI+\beta\sigma_z+2x\sigma_x)\oplus0,\qquad
 S=r\oplus\tfrac12(qI+v\sigma_z+2y\sigma_x)\oplus w,
 \label{block}
\end{equation}
where $r+q+w=1$. Denote the middle blocks of $X$ and $S$ by $C$ and $B$, respectively. For $a\ln r+\Tr C\ln B$ to be finite, one must have $r>0$ and $\supp C\subseteq\supp B$.

Without loss of generality, take $y\ge0$. If $B$ is invertible, the off-diagonal entry of $\ln B$ has the same sign as $y$, while $x>0$, so replacing $y$ by $|y|$ does not decrease the objective function value. If $B$ is singular, the sign of $y$ is determined by the above support condition. At the optimum, the PPT constraint $y^2\le rw$ must be saturated; otherwise, moving a small step from $S$ toward $X$ would increase the objective function value.

\smclaim{Excluding $w=0$}
If $w=0$, then $y=0$. By the support condition and $x>0$, we have $B=\diag(B_1,B_2)>0$. Let $y=\delta$ and $w=\delta^2/r$, and then subtract $w/2$ from each of the two diagonal entries of $B$. This preserves both the trace and the PPT constraint. For sufficiently small $\delta>0$, the resulting state is feasible. The derivative of the objective function at $\delta=0$ is
\[
 2x\,\frac{\ln B_1-\ln B_2}{B_1-B_2}>0 ,
\]
with the quotient taken as $1/B_1$ when the two diagonal entries are equal. This contradicts optimality, so $w>0$, and hence $y>0$.

\begin{samepage}
\smclaim{Excluding a singular middle block}
If $B$ is singular, the support condition gives $B/q=C/b=\proj{u}$, where $\ket u=(\cos u,\sin u)^t$, $0<u<\pi/2$, and $\cos(2u)=\beta/b\ne0$. Moving the weights of the blocks slightly toward the corresponding weights in $X$ yields a first-order gain in the objective function. We give $B_\delta/q_\delta$ a second eigenvalue $\delta^2$ and choose a rotation of order $\delta$ to maintain the PPT constraint at a cost of $O(\delta^2|\ln\delta|)$. For $\delta>0$, let
\[
 r_\delta=r+\delta(a-r),\qquad q_\delta=q+\delta(b-q),\qquad w_\delta=(1-\delta)w .
\]
\par\end{samepage}
\noindent Rotate the eigenbasis of $B$ by $c\delta$, and take the two eigenvalues of $B_\delta/q_\delta$ to be $1-\delta^2,\delta^2$, with the larger eigenvalue corresponding to $\ket{u+c\delta}$. Then the off-diagonal entry of $B_\delta$ is
\[
 y_\delta=\tfrac12 q_\delta(1-2\delta^2)\sin(2u+2c\delta).
\]
For sufficiently small $\delta>0$, $S_\delta$ is positive definite and has unit trace. To test the PPT condition, use a dot above a variable to denote its derivative at $\delta=0$. Then
\[
 \dot y=\frac{b-q}{q}y+cq\cos(2u),\qquad
 \left.\frac{\dd}{\dd\delta}(r_\delta w_\delta-y_\delta^2)\right|_0
 =w(a-2r)-2y\left[\frac{b-q}{q}y+cq\cos(2u)\right].
\]
Since $yq\cos(2u)\ne0$, one can choose a constant $c$ making the last expression positive. The PPT constraint was saturated before the perturbation, so for all sufficiently small $\delta>0$ the perturbed state satisfies the PPT condition. Here the assumption $\beta\ne0$ was used.

\begin{samepage}
If $\ket u$ is measured in the new eigenbasis, the probability of obtaining the smaller eigenvalue is $\sin^2(c\delta)$. Therefore
\[
 \Tr X\ln S_\delta=a\ln r_\delta+b\ln q_\delta+
 b\left[\cos^2(c\delta)\ln(1-\delta^2)+\sin^2(c\delta)\ln\delta^2\right].
\]
The quantity in brackets is $O(\delta^2|\ln\delta|)$. Expanding the first two terms involving the weights gives
\[
 \Tr X\ln S_\delta-\Tr X\ln S
 =\delta\left(\frac{a^2}{r}+\frac{b^2}{q}-1\right)+O(\delta^2|\ln\delta|).
\]
Since $a^2/r+b^2/q\ge(a+b)^2/(r+q)=1/(1-w)>1$, for sufficiently small $\delta>0$ the objective function value must increase. This contradicts optimality, and hence $S>0$.\par
\end{samepage}

\smclaim{Stationarity and uniqueness}
The kernel of $S^\Gamma$ is spanned by $\sqrt w\ket{00}-\sqrt r\ket{11}$. Since $S>0$ and $\rk S^\Gamma=3$, the multiplier method used in deriving Eq.~\eqref{opt} still applies even if $X$ is singular. The adjugate of $S^\Gamma$ is proportional to the orthogonal projection onto its kernel. Absorbing the normalization factor into $\gamma>0$ and using $y=\sqrt{rw}$, we obtain
\[
 \frac ar\oplus\LL_B(C)\oplus0
 =I-\gamma\begin{pmatrix}
 w&0&0&0\\
 0&0&-y&0\\
 0&-y&0&0\\
 0&0&0&r
 \end{pmatrix}.
\]
From the last diagonal entry we get $\gamma=1/r$, and from the first diagonal entry we get $r=a+w$. Let $t=w$; using $y/r=t/y$, the trace condition and the middle-block equation give
\begin{equation}
 r=a+t,\qquad q=b-2t,\qquad y^2=t(a+t),\qquad \LL_B(C)=I+(t/y)\sigma_x .
 \label{blockstat}
\end{equation}

We now prove that this optimal state is unique among all separable states. Note that $z=t/y=y/r=\sqrt{w/r}<1$, so $\LL_S(X)$ has rank three, with nonzero eigenvalues $a/r,1+z,1-z$. If the quadratic form in Eq.~\eqref{hess} vanishes along a direction $T$, then, since the integrand is continuous and nonnegative, we have $TR_u\sqrt X=0$ for every $u>0$. Multiplying on the right by $\sqrt X R_u$ and then integrating over $u$ gives $T\LL_S(X)=0$. Hence $T$ has rank at most one. A Hermitian matrix of trace zero and rank at most one can only be the zero matrix. Therefore, at this optimal point, the Hessian is strictly positive along every nonzero trace-preserving variation. If there were another optimal state, convexity would force the objective function to remain constant along the entire line segment joining the two optimal states, contradicting the positivity above. Hence the optimal state is unique. The linearization argument of Section~S1 also shows that the optimal state is analytic on each of the two half-intervals.

\smclaim{The slope determines a product}
Write
\[
 R=\sqrt{v^2+4y^2}<q,\qquad G=\frac{q+R}{q-R},\qquad F=\ln G,\qquad m=R/F.
\]
In the eigenbasis of $B$, $\LL_B$ divides diagonal entries by the corresponding eigenvalues $(q\pm R)/2$ and multiplies off-diagonal entries by the divided difference $F/R=1/m$. Taking the trace of the matrix equation in Eq.~\eqref{blockstat} gives
\[
 2=\Tr B^{-1}C=\frac{2(bq-\beta v-4xy)}{q^2-R^2}.
\]
Substituting $b-q=2t$ gives $\beta v+4xy=R^2+2tq$. In this basis, taking the commutator with $B$ eliminates the contribution of diagonal entries, so $[B,C]=mz[B,\sigma_x]$. Comparing the upper-right matrix elements on both sides in the ordered basis $(\ket{01},\ket{10})$ and using the trace identity above gives
\begin{equation}
 v(\beta-v)=2tq+4y^2-4xy,\qquad xv-\beta y=zvm .
 \label{elim}
\end{equation}
In particular, since $\beta y\ne0$, necessarily $v\ne0$.

The spectrum of $X$ is fixed. As in Section~S1, the stationarity condition shows that the derivative of the optimal state contributes nothing to the slope of the entanglement curve. Since $\ln B-B/m$ is a scalar multiple of the identity operator and $\Tr C'=0$, we have $\Tr C'\ln B=\Tr C'B/m$. Using $\Tr C'B=v/2+2x'y$ and $x'=-\beta/(4x)$, we obtain
\begin{equation}
 U=-\frac{\dd\EE}{\dd\beta}=\Tr C'\ln B=\frac{xv-\beta y}{2xm}=\frac{zv}{2x}.
 \label{du}
\end{equation}
Thus the slope of the entanglement curve determines the product $zv$. Specifically, from $\beta=b(2\alpha-1)$ and $\EE=(\ln 2)\ER$,
\[
 U=-\frac{\ln 2}{2b}\,\frac{\dd\ER}{\dd\alpha},\qquad zv=2xU .
\]

\begin{samepage}
\smclaim{A quadratic for the remaining coordinate}
Let $K=\CC(\beta)$. We now prove that knowing any one of $U,G,F$ allows one to determine the same set of variables algebraically. From $t=zy$ and $y^2=t(a+t)$ we get $y(1-z^2)=az$. Also, since $2tq+4y^2=2t(b-2t)+4t(a+t)=2(2-b)t$, the first equality in Eq.~\eqref{elim} gives
\begin{equation}
 y=\frac{az}{1-z^2},\qquad t=zy,\qquad v^2=\beta v-\Delta(z)y,\qquad \Delta(z)=2(2-b)z-4x .
 \label{three}
\end{equation}

Take any $Y\in\{U,G,F\}$ and let $L=K(x,Y)$. Suppose $z$ is transcendental over $L$; then the substitution $Z\mapsto z$ gives an isomorphism between the rational function fields $L(Z)$ and $L(z)$. Writing the discriminant of the quadratic equation for $v$ as a function of the formal variable $Z$ gives
\[
 \beta^2-4\Delta(Z)\frac{aZ}{1-Z^2}.
\]
Since $a>0$ and $\Delta(-1)=-2(2-b)-4x\ne0$, the discriminant has a simple pole at $Z=-1$. The square of a rational function can have only poles of even order. Here one only needs to consider the rational function in $Z$, without analytically continuing the actual optimal solution beyond $0<z<1$. Therefore, this quadratic equation is irreducible over $L(z)$, and $1,v$ are linearly independent over this field.\par
\end{samepage}

\smclaim{Recovery from the three quantities}
If $Y=U$, then Eq.~\eqref{du} gives $v=2xU/z\in L(z)$, contradicting the linear independence above.

If $Y=G$, then $q=b-2zy$ and $R=q(G-1)/(G+1)$ both belong to $L(z)$. Since $\beta\ne0$, Eq.~\eqref{three} and $R^2=v^2+4y^2$ give $v=[R^2+\Delta(z)y-4y^2]/\beta\in L(z)$, again yielding a contradiction.

If $Y=F$, divide the second equality in Eq.~\eqref{elim} by $v$ and then use $\Delta(z)y/v=\beta-v$ to obtain
\[
 z\Delta(z)m=x\Delta(z)-\beta\frac{\Delta(z)y}{v}
 =\beta v+x\Delta(z)-\beta^2 .
\]
Multiplying both sides by $F$, substituting $Fm=R$, and then squaring gives
\[
 z^2\Delta(z)^2(v^2+4y^2)=F^2\bigl(\beta v+x\Delta(z)-\beta^2\bigr)^2 .
\]
Replace $v^2$ on both sides by $\beta v-\Delta(z)y$. After expanding and simplifying the square in the parentheses on the right-hand side, the coefficient of $v$ is $\beta^3+2\beta(x\Delta(z)-\beta^2)$. Since $1,v$ are linearly independent over $L(z)$, the coefficients of $v$ on the two sides must be equal, namely
\[
 \beta z^2\Delta(z)^2=\beta F^2\bigl(2x\Delta(z)-\beta^2\bigr).
\]
The left-hand side has degree four in $z$, whereas $F\in L$, so the right-hand side has degree at most one. This contradicts the assumption that $z$ is transcendental over $L$.

Therefore, whichever $Y$ is chosen, $z$ is algebraic over $L$. Since $x$ is algebraic over $K$, $z$ is also algebraic over $K(Y)$. Next, Eq.~\eqref{three} allows one to obtain $y,t,v$ algebraically, and then Eq.~\eqref{elim} gives $m=(xv-\beta y)/(zv)$. From these one can successively obtain $q,R$, and finally $G$ and $F=R/m$. When $Y=U$, Eq.~\eqref{du} shows that $G,F$ both belong to some algebraic extension of $K\langle\EE\rangle$. Taking $Y=G$ and $Y=F$, respectively, gives the two algebraic dependence relations required by the lemma in Section~S2.

\smclaim{The ratio is nonconstant}
As $\beta\to\pm b$, the input state tends to a diagonal state. The diagonal part of $X$ is a separable state; taking it as the reference state gives
\[
 0\le\EE\le b(\ln2)H_2(\alpha)\longrightarrow0.
\]
By lower semicontinuity, the relative entropy of the limiting input state with respect to any accumulation point of $S$ is zero. Therefore all accumulation points of $S$ coincide with the limiting input state. By compactness, $S$ converges to that limit, the two eigenvalues of $B$ tend to $b$ and $0$, respectively, and hence $G\to\infty$. By analyticity, at any point in either of the two half-intervals, the germ of $G$ cannot be constant.

Now take $f=\EE$; only one pair $G,F$ is needed to apply the lemma of Section~S2. When changing back from $\beta$ to $\alpha$, the affine transformation only multiplies the differential operator by a nonzero constant factor, and hence preserves the Liouvillian class. Every open interval in $(0,1)$ contains a nonempty open subinterval not containing $1/2$. This proves Theorem~1.\proofend

\end{document}